\documentclass[aps,prl,reprint,footinbib]{revtex4-2}
\usepackage{hyperref, physics,amssymb,nicematrix,bm,setspace,microtype,siunitx,float,tikz}
\hypersetup{hidelinks}
\newcommand{\mr}[1]{\mathrm{#1}}
\newcommand{\mc}[1]{\mathcal{#1}}
\newcommand{\eq}[1]{\text{$#1$}}
\newcommand{\ms}[1]{\mathsf{#1}}
\newcommand{\hash}{\#}
\newcommand{\phash}{{\phantom\#}}
\newcommand{\phagger}{{\phantom\dagger}}
\allowdisplaybreaks

\begin{document}
\title{Positive Quantum Geometry in Bosonic Bogoliubov Systems}
\author{Erlend Syljuåsen}
\affiliation{Center for Quantum Spintronics, Department of Physics, Norwegian University of Science and Technology, NO-7491 Trondheim, Norway}
\begin{abstract}
We show that the quantum geometric tensor for bosonic Bogoliubov quasiparticles is not generally positive semidefinite. The associated quantum metric therefore need not define a positive distance measure, and conventional quantum-geometric bounds can fail. By decomposing the tensor into two sectors, we construct a distinct positive-semidefinite metric and derive bounds on the Berry curvature and Chern number valid for bosonic Bogoliubov systems. The positive metric enters these bounds, quantifies the change in the many-body distance upon adding a single quasiparticle to the vacuum, and can be probed by transition spectroscopy.
\end{abstract}
\maketitle 
\textit{Introduction}. 
\enlargethispage{\baselineskip}
Any meaningful measure of distance between quantum states should be nonnegative. In parameter-dependent systems, this follows from the positive semidefiniteness of the quantum geometric tensor (QGT) \cite{yu_2025}. The QGT decomposes into the Berry curvature, which governs geometric phases \cite{berry_1984}, and the quantum metric, which measures distances between nearby states and inherits positivity from the QGT \cite{provost_1980}. The same property of the QGT links geometry and topology by imposing lower bounds on the trace and determinant of the metric in terms of the Berry curvature \cite{roy_2014}. These bounds have recently been shown to have important physical implications in diverse contexts \cite{yu_2025}, including for superfluid stiffness in flat-band systems \cite{peotta_2015, liang_2017, xie_2020}, fractional Chern insulator stability \cite{roy_2014, jackson_2015, liu_2025}, quantum metrology \cite{yu_2024}, and topological energy gaps \cite{fu_2024, jankowski_2025, hung_2026}.

In this work, we investigate whether and how these concepts apply to bosonic quasiparticles. Applying the conventional QGT construction to the mode projectors obtained by diagonalizing a general quadratic bosonic Hamiltonian provides a natural starting point. The resulting tensor, known as the symplectic QGT (SQGT) \cite{tesfaye_2025}, combines the already well-established symplectic Berry curvature \cite{shindou_2013, matsumoto_2014, cheng_2016, neumann_2022} with the symplectic quantum metric to describe the quantum geometry of bosonic quasiparticles. The SQGT differs from the conventional QGT because the diagonalizing bosonic Bogoliubov transformation is generally pseudo-unitary and not unitary \cite{colpa_1978}. This stems from bosonic pairing terms, which arise naturally in the description of a wide range of systems, as in quantum magnets \cite{kondo_2020}, bosonic condensates \cite{bogoliubov_1947, utsunomiya_2008, lopes_2017}, and photonic systems \cite{clerk_2010, peano_2016}.

Here we show that the SQGT is not generally positive semidefinite, following directly from the pseudo-unitarity of bosonic Bogoliubov transformations. The symplectic metric therefore need not define a meaningful positive distance measure, and the conventional quantum-geometric bounds need not hold. Yet both the many-body QGT and its metric remain positive semidefinite. This raises the question of how a positive many-body distance measure can emerge from indefinite quasiparticle contributions and whether quantum-geometric bounds relying on positivity can be established in the presence of bosonic pairing.\looseness=-1

We resolve this by decomposing the SQGT into two contributions, which we term the sector-resolved SQGTs. One is positive semidefinite, while the other is negative semidefinite. Their symmetric real parts therefore define sector-resolved metrics describing squared line elements of opposite sign, and their difference yields a meaningful positive-semidefinite metric distinct from the symplectic metric. The definite-sign properties allow us to establish bounds on the symplectic Berry curvature in terms of the sector-resolved metrics and the positive-semidefinite metric. Integrating these bounds over a closed two-dimensional parameter space yields a corresponding constraint on the symplectic Chern number. 

The sector decomposition also establishes a connection between the geometry of Bogoliubov modes and that of many-body states. We identify the two sectors with number-conserving and pairing transitions and express the many-body metric of bosonic Bogoliubov quasiparticle Fock states as an occupation-weighted sum of the sector-resolved metrics. The weights are nonnegative, and the sector metrics enter with opposite signs, ensuring the positive semidefiniteness of the many-body metric. Adding one quasiparticle to the vacuum changes the many-body metric by the positive metric introduced here. Finally, we illustrate the sector-resolved geometry in a topological bosonic Bogoliubov model and show how transition spectroscopy can probe the positive metric and bound the symplectic Berry curvature and Chern number.

\textit{Indefinite quantum geometry.} We first show that the SQGT is not generally positive semidefinite. Consider a general quadratic bosonic Hamiltonian
\begin{equation} \label{eq:hamiltonian}
	\mc{H} = \sum_{i, j = 1}^N \left[ K_{ij} b^\dagger_i b_j + \frac{1}{2} \left( \Delta_{ij} b^\dagger_i b^\dagger_j + \Delta^*_{ji} b_i b_j \right) \right],
\end{equation}
where \eq{b^\dagger_i} (\eq{b_i}) are bosonic creation (annihilation) operators. Hermiticity requires \eq{K = K^\dagger}, and only the symmetric part of the pairing block contributes, so we take \eq{\Delta = \Delta^\ms{T}}. In Nambu form, \eq{\mc{H} = \Phi^\dagger H \Phi / 2} up to an additive constant, where \eq{\Phi^\dagger = (b^\dagger_1, \dots, b^\dagger_N, b_1, \dots, b_N)} is the \eq{2N}-component Nambu row vector. The corresponding Nambu column vector is \eq{\Phi = (\Phi^\dagger \Sigma_x)^\ms{T}}, which leads to the built-in redundancy \eq{H = \Sigma_x H^* \Sigma_x} \cite{tesfaye_2025}. Here we introduced the enlarged Pauli matrices \eq{\Sigma_\alpha = \sigma_\alpha \otimes 1_{N}} for \eq{\alpha \in \{x, y, z\}}, where \eq{\sigma_\alpha} are the usual \eq{2 \times 2} Pauli matrices. A Bogoliubov transformation \eq{\Phi = T \tilde{\Phi}} diagonalizes \eq{\mc{H}} \cite{colpa_1978}, according to
\begin{align} \label{eq:bogoliubov_transformation}
    T^\dagger H T &= E, 
    &
    T^\dagger \Sigma_z T &= \Sigma_z. 
\end{align}
The columns of \eq{T = (u_1, \dots ,u_{2N})} are the quasiparticle Bogoliubov mode vectors with their associated energies in \eq{E = \text{diag}(\varepsilon_1, \dots, \varepsilon_N, \varepsilon_1, \dots, \varepsilon_N)}. We assume stability \cite{flynn_2020}, for which \eq{\varepsilon_n \in \mathbb{R}} and \eq{\varepsilon_n > 0} for all \eq{n}. The second relation in Eq.~\eqref{eq:bogoliubov_transformation} is known as the paraunitary condition \cite{colpa_1978}, which preserves bosonic commutation relations and places \eq{T} in the indefinite unitary group \eq{\mathrm{U}(N, N)} \cite{broadbridge_1979, syljuaasen_2025}. Such transformations leave an indefinite inner product invariant, and the Bogoliubov modes are consequently pseudo-orthonormalized according to \eq{\langle u_n, u_m \rangle_{\Sigma_z} = u^\dagger_n \Sigma_z u^\phagger_m = \tau_n \delta_{nm}} \cite{lein_2019}, where \eq{\tau_n=+1} for the first \eq{N} modes and \eq{\tau_n=-1} for the remaining \eq{N} modes. We refer to these as positive- and negative-norm Bogoliubov modes, respectively. Either set contains complete information about the quasiparticle spectrum because of the Nambu redundancy. By convention we use the positive-norm modes to represent physical quasiparticles.

\begin{figure*}[htb]
    \includegraphics[width=\textwidth]{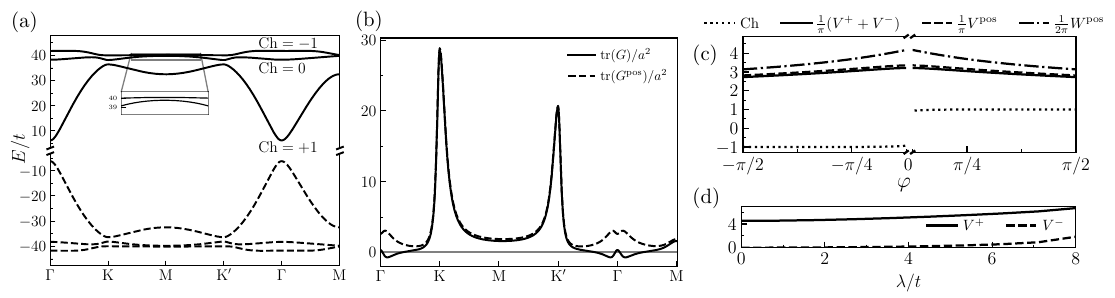}
    \caption{Sector-resolved quantum geometry in a kagome-lattice topological bosonic Bogoliubov model. 
    (a) Band structure along a high-symmetry path in the Brillouin zone. Solid lines denote the positive-norm bands and dashed lines their negative-norm partners displayed at negative energy.
    (b) Traces of the symplectic metric and its positive semidefinite counterpart divided by the square of the lattice constant for the lowest positive-norm band along the same high-symmetry path. The sign change of the former shows that the symplectic metric is not positive semidefinite.
    (c) Symplectic Chern number and geometric quantities demonstrating the global bound for the lowest positive-norm band as functions of flux.
    (d) Sector-resolved quantum volumes of the lowest positive-norm band as functions of pairing strength. The parameters used are \eq{\omega_0/t=40}, with \eq{\varphi=\pi/2} in (a, b, d), \eq{\lambda_0/t=4} and \eq{\lambda_1/t=8} in (a, b, c), \eq{\lambda_0=\lambda/2} and \eq{\lambda_1=\lambda} in (d).
    }
    \label{fig:kagome}
\end{figure*}

We now allow the Hamiltonian to depend smoothly on parameters \eq{\lambda = (\lambda_1, \lambda_2, \dots)}, and consider a selected set of positive-norm modes described by \eq{P(\lambda) = \sum_{n \in S} P_n(\lambda)}. The mode projectors are \eq{P_n = \tau^\phagger_n u^\phagger_n u_n^\dagger \Sigma_z} \cite{tesfaye_2025}, satisfy \eq{P_n P_m=\delta_{nm} P_n} and are self-adjoint with respect to the indefinite inner product, \eq{P_n = \Sigma_z P^\dagger_n \Sigma_z}, consistent with the pseudo-orthonormality of the modes \cite{lein_2019}. Changes in the selected modes are captured by \eq{\partial_\mu P} with \eq{\partial_\mu = \partial_{\lambda_\mu}}, from which the SQGT is constructed following Ref.~\cite{tesfaye_2025}:
\begin{equation} \label{eq:sqgt_first}
    Q_{\mu \nu} = \Tr[(\partial_\mu P)(I - P)(\partial_\nu P)] = G_{\mu \nu} - \frac{i}{2} F_{\mu \nu}.
\end{equation}
Unlike the conventional QGT, the SQGT is not generally positive semidefinite. This is apparent already for a single-mode Hamiltonian, \eq{N = 1} in Eq.~\eqref{eq:hamiltonian}, with real coefficients. The positive- and negative-norm modes admit the standard parameterization \eq{u_1 = (\cosh x, \sinh x)^\ms{T}} and \eq{u_2 = (\sinh x, \cosh x)^\ms{T}} \cite{colpa_1978}. Direct evaluation of the SQGT describing the positive-norm mode gives \eq{Q_{xx} = -1}, ruling out positive semidefiniteness. More generally, even when \eq{P} projects only onto positive-norm modes, its complement \eq{I - P} contains both positive- and negative-norm modes. These contribute to the SQGT with their respective norm signs, making it generally indefinite. We also show this explicitly in the Supplemental Material (SM) \cite{SM}. The lack of positivity means that the real symmetric part, the symplectic metric \eq{G}, can yield squared line elements of either sign. The interpretation of the imaginary antisymmetric part as encoding the symplectic Berry curvature \eq{F} is unaffected, but the conventional positivity-based bounds relating \eq{G} and \eq{F} can fail.

\textit{Sector-resolved SQGT and bounds.}
We now construct a positive-semidefinite metric and derive quantum-geometric bounds valid for bosonic Bogoliubov systems. Resolving the complementary projector \eq{C = I - P} into its positive- ($+$) and negative-norm ($-$) parts as \eq{C = C^+ + C^-}, we define the decomposition
\begin{align}  \label{eq:SQGT}
    Q &= Q^+ + Q^-,
    &
    Q^\pm_{\mu \nu} &= \Tr[(\partial_\mu P) C^\pm (\partial_\nu P)].
\end{align}
The intermediate modes in each sector-resolved SQGT have a fixed norm sign, making \eq{Q^+} positive semidefinite and \eq{Q^-} negative semidefinite. Equivalently, \eq{\pm Q^\pm \succeq 0}. We further decompose the sector-resolved SQGTs into their metric and Berry curvature contributions \footnote{The decomposition into a real symmetric part and an imaginary antisymmetric part follows from the Hermiticity of \eq{Q^\pm}. To see this, note that cyclicity of the trace gives $\Tr(O)^* = \Tr(O^\dagger) = \Tr(\Sigma_z O^\dagger \Sigma_z) = \Tr(O^\hash)$. Together with the self-adjointness of $P$ and $C^\pm$, this yields $(Q^\pm_{\mu \nu})^* = \Tr\{[(\partial_\mu P) C^\pm (\partial_\nu P)]^\hash\} = \Tr[(\partial_\nu P) C^\pm (\partial_\mu P)] = Q^\pm_{\nu \mu}$}, \eq{Q^\pm_{\mu\nu}=G^\pm_{\mu\nu}-iF^\pm_{\mu\nu}/2}. The real symmetric parts inherit \eq{\pm G^\pm \succeq 0}, so each sector defines a nonnegative squared line element \eq{\dd s^2_\pm = \pm G^\pm_{\mu \nu} \dd \lambda^\mu \dd \lambda^\nu}. A natural combination of the two sector-resolved metrics is therefore \eq{G^{\mr{pos}} = G^+ - G^-}, which is generally distinct from \eq{G = G^+ + G^-}. The metric \eq{G^\mr{pos}} gives the total squared line element \eq{\dd s^2 = \dd s^2_+ + \dd s^2_-}, is positive semidefinite by construction, and enters the bounds below.

From \eq{\pm Q^\pm \succeq 0}, we obtain for any pair of parameter-space directions (see the SM \cite{SM})
\begin{equation} \label{eq:sector_resolved_bound}
    \abs{F^\pm_{\mu\nu}} \leq 2\sqrt{\det[\pm G^\pm_{(\mu\nu)}] } \leq \Tr[\pm G^\pm_{(\mu\nu)}],
\end{equation}
where \eq{G^\pm_{(\mu \nu)}} denotes the \eq{2 \times 2} submatrix of \eq{G^\pm} along \eq{\mu} and \eq{\nu}. The sign in the determinant term makes positivity manifest, although it is insensitive to it. Using the triangle inequality \eq{\abs{F_{\mu \nu}} = \abs{F^+_{\mu \nu} + F^-_{\mu \nu}} \leq \abs{F^+_{\mu \nu}} + \abs{F^-_{\mu \nu}}} together with Eq.~\eqref{eq:sector_resolved_bound}, we obtain
\begin{equation} \label{eq:local_bound}
\begin{split}
    \abs{F_{\mu \nu}} &\leq 2\sqrt{\det G^+_{(\mu \nu)}} + 2\sqrt{\det G^-_{(\mu \nu)}} 
    \\
    &\leq 2 \sqrt{\det G^\mr{pos}_{(\mu \nu)}} \leq \Tr G^\mr{pos}_{(\mu \nu)}.
\end{split}
\end{equation}
If the selected modes remain isolated throughout a closed two-dimensional parameter space, integrating the local bounds yields the corresponding global bounds
\vspace{-0.1cm}
\begin{equation} \label{eq:global_bound}
    \abs{\text{Ch}} \leq \frac{1}{\pi} \left( V^+ + V^- \right) \leq \frac{1}{\pi} V^\mr{pos} \leq \frac{1}{2\pi} W^\mr{pos},
\end{equation}
where the symplectic Chern number is defined through \eq{2\pi \mr{Ch} = \int \dd^2 \lambda \, F_{\mu \nu}} \cite{shindou_2013}, and
\vspace{-0.1cm}
\begin{align}
    V^s &= \int \!\! \dd^2 \lambda \, \sqrt{\det G^s_{(\mu \nu)}},
    &
    W^\mr{pos} &= \int \!\! \dd^2 \lambda \, \Tr G^\mr{pos}_{(\mu \nu)},
\end{align}
with \eq{s \in \{+, -, \mr{pos}\}}. As shown below, \eq{G^-} is associated with pairing processes and therefore vanishes in the number-conserving limit \eq{\Delta = 0}, where our bounds reduce to the conventional ones of Refs.~\cite{roy_2014, yu_2025}. The inclusion of pairing is nevertheless nontrivial since the sector-resolved volume contributions enter additively and the weaker bounds involve \eq{G^\mr{pos}} introduced above. \looseness=-1

\textit{Topological bosonic Bogoliubov model.}
We illustrate the sector-resolved geometry and bounds using a bosonic extension of a kagome-lattice quantum anomalous Hall model introduced in Refs.~\cite{ohgushi_2000, chaudhary_2021}. This model is also closely related to parametrically driven photonic systems \cite{peano_2015, chaudhary_2021}. The Hamiltonian takes the form of Eq.~\eqref{eq:hamiltonian} with
\begin{align}
    K_{ij} &= \omega_0 \delta_{ij} - t_{ij} \delta_{\langle i, j \rangle},
    &
    \Delta_{ij} &= -\lambda_0 \delta_{ij} - \lambda_1 \delta_{\langle i, j \rangle},
\end{align}
specified by the onsite energy \eq{\omega_0}, onsite pairing amplitude \eq{\lambda_0}, complex nearest-neighbor hopping \eq{t_{ij} = te^{i\varphi_{ij}}}, and nearest-neighbor pairing amplitude \eq{\lambda_1}. The hopping phases are chosen to accumulate a net flux \eq{\varphi} around each elementary triangle of the kagome lattice. This breaks time-reversal symmetry and allows the Bogoliubov bands to have nonzero symplectic Chern numbers, which can change as the flux is varied \cite{chaudhary_2021}. We Fourier transform and diagonalize the Hamiltonian to compute the sector-resolved SQGTs as detailed in the SM \cite{SM}.

The three-site unit cell gives rise to three positive-norm bands and their three negative-norm Nambu partners, all shown in Fig.~\ref{fig:kagome}(a). The relevant parameter space is the two-dimensional Brillouin zone, \eq{\lambda = (k_x, k_y)}, where we focus on the quantum geometry of the lowest positive-norm band as a representative example. Figure~\ref{fig:kagome}(b) compares the traces of the symplectic metric \eq{G} and our constructed positive semidefinite metric \eq{G^\mr{pos}}. Near the \eq{\Gamma} point, the trace of \eq{G} is negative, implying at least one negative eigenvalue and ruling out positive semidefiniteness of the symplectic metric. By construction \eq{G^\mr{pos}} remains positive semidefinite. The difference \eq{G - G^\mr{pos} = 2 G^-} near the \eq{\Gamma} point reflects the stronger coupling with negative-norm modes, which increases the magnitude of \eq{G^-}. Figure~\ref{fig:kagome}(c) shows the symplectic Chern number and the geometric quantities entering our global bounds as functions of flux. The results demonstrate that the bounds are satisfied on both sides of the topological transition. Figure~\ref{fig:kagome}(d) shows the sector-resolved quantum volumes as the pairing strength is increased. While \eq{V^+} remains finite, \eq{V^-} emerges as pairing mixes positive- and negative-norm modes. This points to a direct many-body interpretation of the two sectors, which we examine next through the many-body metric.

\textit{Many-body geometry from quasiparticle geometry.}
We consider an isolated nondegenerate many-body eigenstate \eq{\ket{\Theta(\lambda)}} of the quadratic bosonic Hamiltonian in Eq.~\eqref{eq:hamiltonian}. The infinitesimal squared distance between nearby many-body states can be written in terms of the many-body quantum metric as~\cite{provost_1980}
\begin{equation}
    \dd S^2 = 1 - \abs{\ip{\Theta(\lambda)}{\Theta(\lambda + \dd \lambda)}}^2 = \mc{G}_{\mu \nu} \dd \lambda^\mu \dd \lambda^\nu.
\end{equation}
The many-body metric \eq{\mc{G}} is positive semidefinite, reflecting the ordinary Hilbert-space inner product of many-body states \cite{yu_2025}. To relate the many-body metric to the single-particle sector-resolved metrics, we use its spectral representation in terms of transitions between many-body eigenstates generated by \eq{\partial_\mu \mc{H}} \cite{SM}. In the Bogoliubov quasiparticle basis, the Hamiltonian is \eq{\mc{H}=\sum_{n=1}^N \varepsilon_n \beta_n^\dagger \beta^\phagger_n}, where \eq{\beta^\dagger_n} (\eq{\beta_n}) creates (annihilates) a quasiparticle in mode \eq{n}. The Hamiltonian derivative then takes up to an irrelevant constant the general quadratic form \cite{SM},
\begin{equation} \label{eq:hamiltonian_derivative}
    \partial_\mu \mc{H} = \!\!\!\!\sum_{n, m = 1}^N \left[A^\mu_{nm} \beta^\dagger_n \beta^{\phantom\dagger}_m + \frac{1}{2} \left(B^\mu_{nm} \beta^\dagger_n \beta^\dagger_m + B^{\mu *}_{mn} \beta^{\phantom\dagger}_n \beta^{\phantom\dagger}_m \right) \right].
\end{equation}
The matrix elements \eq{A^\mu_{nm} = u^\dagger_n (\partial_\mu H) u_m} describe number-conserving transitions between positive-norm modes, while \eq{B^\mu_{nm} = u^\dagger_n (\partial_\mu H) u_{m+N}} couples positive- and negative-norm modes through quasiparticle pair creation and annihilation. For a many-body eigenstate with definite quasiparticle occupations, these processes induce transitions to orthogonal quasiparticle-number sectors and therefore contribute independently to the metric. Evaluating the corresponding transition amplitudes and expressing them in terms of quasiparticle Bogoliubov mode projectors, as detailed in the SM \cite{SM}, we obtain
\begin{equation} \label{eq:many_body_decomposition}
    \mc{G}_{\mu \nu} = \sum_{\substack{n, m = 1 \\ n \neq m}}^NG^{+, nm}_{\mu \nu} w^{(0)}_{nm} + \sum_{n, m = 1}^N \left(-G^{-, nm}_{\mu \nu}\right) w^{(2)}_{nm}.
\end{equation}
Here, \eq{G^{\pm, nm}_{\mu \nu} = \Re \Tr[(\partial_\mu P_n) C^\pm_m (\partial_\nu P_n)]} is the contribution of intermediate mode \eq{m} to the sector-resolved metric of mode \eq{n}. The nonnegative weights \eq{w^{(0)}_{nm}} and \eq{w^{(2)}_{nm}} encode the occupation dependence of number-conserving and pair transitions, respectively, and are given in the SM \cite{SM}. Equation~\eqref{eq:many_body_decomposition} thus establishes the connection between the many-body metric and the sector-resolved metrics, showing that the former is built from the positive-semidefinite contributions \eq{\pm G^\pm} and identifying the two sectors with number-conserving and pairing transitions, respectively. For these pure states, the many-body metric \eq{\mc{G}} also determines the quantum Fisher information matrix~\cite{braunstein_1994}, connecting the sector-resolved geometry to quantum parameter estimation.

The roles of the two sectors become particularly clear when comparing two simple many-body states. For the quasiparticle vacuum \eq{\ket{0}} defined by \eq{\beta_n \ket{0} = 0}, the occupation weights are \eq{w^{(0)}_{nm} = 0} and \eq{w^{(2)}_{nm} = 1/2}. The many-body vacuum metric therefore receives contributions exclusively from \eq{G^-}. For a single-quasiparticle state \eq{\ket{l} = \beta^\dagger_l \ket{0}}, the weights are \eq{w^{(0)}_{nm} = \delta_{ml}} and \eq{w^{(2)}_{nm} = (1 + \delta_{nl} + \delta_{ml}) / 2}, so its many-body metric receives contributions from both sectors. As shown in the SM~\cite{SM}, subtracting the many-body vacuum metric \eq{\mc{G}^{\ket{0}}} from the single-quasiparticle one \eq{\mc{G}^{\ket{l}}} yields
\begin{equation} \label{eq:difference_metric}
    \mc{G}^{\ket{l}}_{\mu\nu} - \mc{G}^{\ket{0}}_{\mu\nu} = G^{\mr{pos},l}_{\mu\nu}.
\end{equation}
Here, \eq{G^{\mr{pos},l}_{\mu\nu}} is the positive-semidefinite metric introduced above for Bogoliubov mode \eq{l}. It follows from Eq.~\eqref{eq:difference_metric} that this metric has a direct physical interpretation as the change in the squared many-body distance induced by adding a quasiparticle to the vacuum. We next show how transition spectroscopy can distinguish the two sectors and probe this metric.

\textit{Dynamical signature.}
Consider a weak periodic modulation of the Hamiltonian parameters about a reference point \eq{\lambda_\star} according to \eq{\lambda(t) = \lambda_\star + \delta \lambda(t)}. To linear order in \eq{\delta \lambda}, the modulation adds the perturbation \eq{\mc{V}(t) = \sum_\mu \delta \lambda_\mu(t) \partial_\mu \mc{H}|_{\lambda = \lambda_\star}}. We take a monochromatic modulation \eq{\delta \lambda_\mu(t) = f_\mu(\omega) e^{-i\omega t} + f^*_\mu(\omega) e^{i\omega t}} with \eq{\omega > 0} and \eq{f_\mu(\omega) = A v_\mu / \omega}, where \eq{A} sets the modulation strength and the real unit vector \eq{v} specifies its direction in parameter space. The \eq{1/\omega} scaling gives rise to the following known relation between the frequency-integrated transition rate and the many-body quantum metric \cite{ozawa_2018}. We denote by \eq{\Gamma^{\ket{\Theta} \to \ket*{\Theta'}}(\omega)} the transition rate given by Fermi's golden rule between the initial and final many-body eigenstates \eq{\ket{\Theta}} and \eq{\ket{\Theta'}}. Integrating over positive frequencies and summing over final states \eq{\Theta' \neq \Theta} yields (see Ref.~\cite{ozawa_2018} or the SM \cite{SM}),
\begin{equation} \label{eq:rate} 
    \Gamma^{\ket{\Theta}} = \int\limits^\infty_0 \!\! \dd \omega \!\! \sum_{\Theta' \neq \Theta} \! \Gamma^{\ket{\Theta} \to \ket*{\Theta'}}(\omega) = 2\pi \abs{A}^2 v^\ms{T} \mc{G}(\lambda_\star) v.
\end{equation} 
Together with Eq.~\eqref{eq:many_body_decomposition}, this relates the integrated transition rate to the sector-resolved single-particle Bogoliubov mode geometry. Comparing transition spectra of many-body states prepared with different quasiparticle occupations therefore provides a way to disentangle the two sector-resolved contributions \footnote{A related spectroscopy protocol was proposed in Ref.~\cite{tesfaye_2025}. Their transition rate calculation considers only quasiparticle-number-conserving processes, which probe the positive-sector contribution. Here, we also include pair-creation and annihilation processes to obtain the full many-body metric.}. 

As an application of the derived bounds, we compare the integrated transition rates of the single-quasiparticle state \eq{\ket{l}} and the quasiparticle vacuum \eq{\ket{0}}. For modulation along a single parameter direction \eq{\mu}, Eqs.~(\ref{eq:difference_metric}, \ref{eq:rate}) give
\begin{equation}
    \Delta \Gamma_\mu^{\ket{l}} = \Gamma^{\ket{l}}_\mu - \Gamma^{\ket{0}}_\mu = 2\pi \abs{A}^2 G^{\mr{pos}, l}_{\mu \mu}(\lambda_\star).
\end{equation}
Adding the responses along two directions \eq{\mu} and \eq{\nu} at equal modulation strength yields the trace entering in Eq.~\eqref{eq:local_bound},
\begin{equation}
    \frac{1}{2\pi \abs{A}^2} \left(\Delta \Gamma^{\ket{l}}_\mu + \Delta \Gamma^{\ket{l}}_\nu \right) = \Tr G^{\mr{pos}, l}_{(\mu \nu)}(\lambda_\star) \geq \abs{F^l_{\mu \nu}(\lambda_\star)}.
\end{equation}
The two vacuum-subtracted responses thus bound the magnitude of the symplectic Berry curvature at \eq{\lambda_\star}. For a mode that remains isolated over a closed two-dimensional parameter space, repeating the measurement across that space and integrating gives an upper bound on the magnitude of its symplectic Chern number. Since the Chern number is integer-valued, an upper bound on its magnitude below unity implies that it vanishes. This protocol requires preparing both states at each reference point and measuring their transition rates. One possible platform for testing the bound is a parametrically driven superconducting cavity \cite{kono_2017}, with the pump amplitude and phase as control parameters and photon-number readout to resolve the transitions.

\textit{Concluding remarks.}
We have introduced a positive-semidefinite quantum metric for bosonic Bogoliubov quasiparticles and established bounds on the associated Berry curvature and Chern number. Both the metric and the bounds differ from the conventional ones, which are not generally applicable because the associated quantum geometric tensor need not be positive semidefinite in the presence of bosonic pairing. The positive metric quantifies the change in the infinitesimal squared distance between many-body states upon adding a single quasiparticle to the vacuum. This allows the positive metric to be probed by transition spectroscopy. More broadly, given the many recent applications of conventional quantum-geometric bounds, our results provide a starting point for exploring analogous constraints on topology and physical properties in bosonic Bogoliubov systems.

\textit{Acknowledgments.}
This work was supported by the Research Council of Norway through Grant No. 262633 ``Center of Excellence on Quantum Spintronics''.

\bibliography{references}

\clearpage
\onecolumngrid
\appendix
\setcounter{equation}{0}
\renewcommand{\theequation}{S\arabic{equation}}
\begin{center}
    {\large \bfseries Supplemental Material for \\ ``Positive Quantum Geometry in Bosonic Bogoliubov Systems''}
    {\large \\[0.5cm]}
    {\normalsize Erlend Syljuåsen\\}
    \textit{\normalsize Center for Quantum Spintronics, Department of Physics, \\ Norwegian University of Science and Technology, NO-7491 Trondheim, Norway}
\end{center}
\vspace{0.25cm}

\begin{center}
\begin{minipage}{\textwidth}
{\centering \bfseries \large Contents\par}
\vspace{0.25cm}
\begin{tabular*}{\textwidth}{@{}ll@{\extracolsep{\fill}}r@{}}
A & \hyperref[sm:geometry]{Sector-resolved quantum geometry and bounds}
  & \pageref{sm:geometry} \\
B & \hyperref[sm:model]{Topological bosonic Bogoliubov model}
  & \pageref{sm:model} \\
C & \hyperref[sm:manybody]{Many-body quantum metric in the quasiparticle basis}
  & \pageref{sm:manybody} \\
D & \hyperref[sm:rates]{Many-body quantum metric and transition rates}
  & \pageref{sm:rates}
\end{tabular*}
\end{minipage}
\end{center}

\vspace{0.5cm}
\begin{center}
    {\bfseries \large A: Sector-resolved quantum geometry and bounds}
\end{center} \label{sm:geometry}
\noindent In this appendix, we show that the SQGT need not be positive semidefinite and derive the bounds stated in the main text.\looseness=-1

\begin{flushleft}
    {\bfseries A.1 Indefiniteness of the SQGT}
\end{flushleft}
\noindent We begin by rewriting the SQGT using projector identities. Differentiating \eq{P = P^2} gives \eq{\partial_\mu P = P (\partial_\mu P) + (\partial_\mu P) P}. Applying \eq{P} from both the left and right yields \eq{P(\partial_\mu P)P = 0}. Similarly, using \eq{C = I - P}, one finds \eq{C(\partial_\mu P)C = 0}. It follows that \eq{\partial_\mu P} couples the projected subspace only to its complement,
\begin{equation} \label{eqA:projector_identity}
    \partial_\mu P = P (\partial_\mu P) C + C (\partial_\mu P) P.
\end{equation}
Inserting this decomposition into Eq.~\eqref{eq:sqgt_first} of the main text gives
\begin{equation}
    Q_{\mu \nu} = \Tr(M^\hash_\mu M^\phash_\nu), \qq{where} M_\mu = C (\partial_\mu P) P.
\end{equation}
Here, we use the symbol \eq{\hash} to denote the adjoint of an operator \eq{O} with respect to the indefinite inner product defined by \eq{\langle v, O w \rangle_{\Sigma_z} = \langle O^\hash v, w \rangle_{\Sigma_z}}, which gives \eq{O^\hash = \Sigma_z O^\dagger \Sigma_z} \cite{lein_2019}. The bosonic Bogoliubov mode projectors are self-adjoint with respect to this indefinite inner product \cite{lein_2019}, so \eq{P = P^\hash} and \eq{C = C^\hash}. To test positive semidefiniteness of the SQGT, we let \eq{x} be an arbitrary complex vector in parameter space and consider
\begin{equation}
    x^\dagger Q x = \sum_{\mu \nu} x_\mu^* Q^{\phantom*}_{\mu \nu} x^{\phantom*}_\nu =  \Tr[M^\hash(x) M(x)] = \Tr[P M^\hash(x) C M(x)],
\end{equation}
where \eq{M(x) = \sum_\mu x_\mu M_\mu} and \eq{M^\hash(x) = \sum_\mu x^*_\mu M^\hash_\mu}. Using the mode decompositions of the projectors \eq{P = \sum_{n \in S} \tau^\phagger_n u^\phagger_n u^\dagger_n \Sigma_z} and \eq{C = \sum_{m \in \bar{S}} \tau^\phagger_m u^\phagger_m u^\dagger_m \Sigma_z}, where \eq{S} denotes the selected set of modes and \eq{\bar{S}} its complement, we obtain
\begin{equation}
\begin{split}
	\Tr[P M^\hash(x) C M(x)] &= \sum_{n \in S} \sum_{m \in \bar{S}} \Tr[\tau^\phagger_n u^\phagger_n u^\dagger_n \Sigma_z M^\hash(x) \tau^\phagger_m u^\phagger_m u^\dagger_m \Sigma_z M(x)] 
	\\
	&= \sum_{n \in S} \sum_{m \in \bar{S}} \tau_n \tau_m \langle u_n, M^\hash(x) u_m \rangle_{\Sigma_z} \langle u_m, M(x) u_n \rangle_{\Sigma_z}.
\end{split}
\end{equation}
Finally, using the defining adjoint relation together with conjugate symmetry of the indefinite inner product,  \eq{\langle u_n, M^\hash(x) u_m \rangle_{\Sigma_z} = \langle M^\hash(x) u_m, u_n \rangle_{\Sigma_z}^* = \langle u_m, M(x) u_n \rangle_{\Sigma_z}^*}, gives
\begin{equation} \label{eq:SM_indefinite}
    x^\dagger Q x =  \sum_{n \in S} \sum_{m \in \bar{S}} \tau_n \tau_m \left|\langle u_m, M(x)u_n\rangle_{\Sigma_z}\right|^2.
\end{equation}
This expression shows that the SQGT is not generally positive semidefinite. Although each squared matrix element is nonnegative, it is multiplied by the product \eq{\tau_n\tau_m}, which is negative whenever the two modes have opposite norm signatures. Since the complementary subspace generally contains both positive- and negative-norm modes, negative contributions can occur, and hence \eq{x^\dagger Q x} is not guaranteed to be nonnegative for arbitrary \eq{x}.

\begin{flushleft}
    {\noindent \bfseries A.2 Bounds on the sector-resolved symplectic Berry curvature} 
\end{flushleft}

\noindent We first show that \eq{Q^+} and \eq{Q^-} are positive and negative semidefinite, respectively. From Eq.~\eqref{eq:SM_indefinite}, each contribution is weighted by the product of norm signatures \eq{\tau_n \tau_m}. Since \eq{P} projects only onto physical positive-norm modes, we have \eq{\tau_n = 1} for all \eq{n \in S}. Restricting the complementary subspace to the positive-norm modes therefore gives \eq{\tau_m = +1} for all \eq{m \in \bar{S}} and hence \eq{Q^+ \succeq 0}. Similarly, restricting to the negative-norm modes gives \eq{\tau_m = -1} and hence \eq{Q^- \preceq 0}. Equivalently \eq{\pm Q^\pm \succeq 0}. For any pair of parameter space directions \eq{(\mu, \nu)} with \eq{\mu \neq \nu}, we next consider the corresponding \eq{2 \times 2} block of the sector-resolved SQGTs
\begin{equation}
    Q^\pm_{(\mu \nu)} =
    \begin{pmatrix}
        G^\pm_{\mu \mu}, & G^\pm_{\mu \nu} - \frac{i}{2} F^\pm_{\mu \nu}
        \\
        G^\pm_{\nu \mu} - \frac{i}{2} F^\pm_{\nu \mu}, & G^\pm_{\nu \nu}
    \end{pmatrix}
    =
    \begin{pmatrix}
        G^\pm_{\mu \mu}, & G^\pm_{\mu \nu} - \frac{i}{2} F^\pm_{\mu \nu}
        \\
        G^\pm_{\mu \nu} + \frac{i}{2} F^\pm_{\mu \nu}, & G^\pm_{\nu \nu}
    \end{pmatrix},
\end{equation}
where we used \eq{G^\pm_{\mu \nu} = G^\pm_{\nu \mu}} and \eq{F^\pm_{\mu \nu} = - F^\pm_{\nu \mu}}. This \eq{2 \times 2} matrix is Hermitian, and since \eq{\pm Q^\pm_{(\mu \nu)} \succeq 0}, the eigenvalues of \eq{\pm Q^\pm_{(\mu \nu)}} are real and nonnegative. Therefore, the determinant satisfies
\begin{align}
    0 \leq \det[\pm Q^\pm_{(\mu \nu)}] = G^\pm_{\mu \mu} G^\pm_{\nu \nu} - \left[G^\pm_{\mu \nu} G^\pm_{\mu \nu} + \frac{1}{4} \left(F^\pm_{\mu \nu} \right)^2 \right].
\end{align}
Rearranging gives
\begin{equation} \label{eq:S_inequality}
    \abs{F^\pm_{\mu \nu}} \leq 2 \sqrt{\det[\pm G^\pm_{(\mu \nu)}]}.
\end{equation}
A weaker bound follows from 
\begin{equation}
    0 \leq \left(G^\pm_{\mu \mu} - G^\pm_{\nu \nu} \right)^2 + 4 \left(G^\pm_{\mu \nu} \right)^2 = \left(G^\pm_{\mu \mu} + G^\pm_{\nu \nu} \right)^2 - 4 G^\pm_{\mu \mu} G^\pm_{\nu \nu} + 4 \left(G^\pm_{\mu \nu} \right)^2 = \left(\Tr[G^\pm_{(\mu \nu)}] \right)^2 - 4 \det[G^\pm_{(\mu \nu)}].
\end{equation}
Since \eq{\pm G^\pm \succeq 0}, the eigenvalues of the symmetric matrix \eq{\pm G^\pm_{(\mu\nu)}} are real and nonnegative. Therefore, its trace and determinant are also nonnegative, giving
\begin{equation} \label{eq:S_inequality_2}
    2\sqrt{\det[\pm G^\pm_{(\mu \nu)}]} \leq \Tr[\pm G^\pm_{(\mu \nu)}]. 
\end{equation}
Combining this inequality with Eq.~\eqref{eq:S_inequality} yields the sector-resolved bound in the main text. 

\begin{flushleft}
    {\bfseries A.3 Bounds on the symplectic Berry curvature}
\end{flushleft}
\noindent Using the triangle inequality combined with Eqs.~(\ref{eq:S_inequality}, \ref{eq:S_inequality_2}), we obtain
\begin{equation} \label{eq:S_inequality3}
    \abs{F_{\mu \nu}} = \abs{F^+_{\mu \nu} + F^-_{\mu \nu}} \leq \abs{F^+_{\mu \nu}} + \abs{F^-_{\mu \nu}} \leq 2\sqrt{\det[+G^+_{(\mu \nu)}]} + 2\sqrt{\det[-G^-_{(\mu \nu)}]} \leq \Tr[+G^+_{(\mu \nu)} - G^-_{(\mu \nu)}] = \Tr[G^\mr{pos}_{(\mu \nu)}].
\end{equation}
To bound the curvature using \eq{G^\mr{pos}} alone, we apply the determinant and trace arguments of Sec.~A.2 to the positive-semidefinite tensor
\begin{equation}
    \tilde{Q} = Q^+ - (Q^-)^* = G^+ - \frac{i}{2} F^+ - \left(G^- + \frac{i}{2} F^- \right) = G^\mr{pos} - \frac{i}{2} F,
\end{equation}
which gives
\begin{equation}
    \abs{F_{\mu \nu}} \leq 2 \sqrt{\det G^\mr{pos}_{(\mu \nu)}} \leq \Tr G^\mr{pos}_{(\mu \nu)}.
\end{equation}
The Minkowski determinant inequality,
\begin{equation} \label{eq:S_inequality4}
    \sqrt{\det G^\mr{pos}_{(\mu \nu)}} = \sqrt{\det\Big[+G^+_{(\mu \nu)} - G^-_{(\mu \nu)}\Big]} \geq \sqrt{\det\Big[+G^+_{(\mu \nu)}\Big]} + \sqrt{\det\Big[-G^-_{(\mu \nu)}\Big]},
\end{equation}
places the determinant bound in terms of \eq{G^\mr{pos}} between the sector-resolved determinant bound and the trace bound. Finally, combining Eqs.~(\ref{eq:S_inequality3}, \ref{eq:S_inequality4}) yields the chain of inequalities stated in the main text.

\clearpage
\begin{center}
    {\bfseries \large B: Topological bosonic Bogoliubov model}
\end{center}
\label{sm:model}
\noindent In this appendix, we restate the topological bosonic Bogoliubov model described in Ref.~\cite{chaudhary_2021} and use it to compute the sector-resolved SQGTs.

\begin{flushleft}
    {\bfseries B.1 Kagome crystal}
\end{flushleft}
\noindent A kagome crystal consists of a triangular Bravais lattice with a three-site basis. We choose the primitive lattice vectors
\begin{align}
    \bm{a}_1 &= 2a \bm{e}_x,
    &
    \bm{a}_2 &= 2a \left( \frac{1}{2} \bm{e}_x + \frac{\sqrt{3}}{2} \bm{e}_y \right),
\end{align}
where \eq{a} is the nearest-neighbor distance. The Bravais lattice sites are located at \eq{\bm{R} = n_1 \bm{a}_1 + n_2 \bm{a}_2} with \eq{n_1, n_2 \in \mathbb{Z}}. The three basis sites are positioned at \eq{\bm{r}_A = \bm{0}, \bm{r}_B = \bm{a}_1 / 2} and \eq{\bm{r}_C = \bm{a}_2 / 2}, such that a site on sublattice \eq{\alpha \in \{A, B, C\}} in the unit cell at \eq{\bm{R}} is located at \eq{\bm{R}+\bm{r}_\alpha}. The corresponding reciprocal lattice vectors are
\begin{align}
    \bm{b}_1 &= \frac{\pi}{a} \left(\bm{e}_x - \frac{1}{\sqrt{3}} \bm{e}_y \right),
    &
    \bm{b}_2 &= \frac{\pi}{a} \frac{2}{\sqrt{3}} \bm{e}_y.
\end{align}
The first Brillouin zone (1BZ) is hexagonal, with its zone center at \eq{\bm{\Gamma} = \bm{0}}, two inequivalent corners at \eq{\bm{K} = 2\bm{b}_1/3 + \bm{b}_2/3} and \eq{\bm{K}' = \bm{b}_1/3 + 2\bm{b}_2/3}, and an edge midpoint at \eq{\bm{M} = (\bm{b}_1 + \bm{b}_2)/2}.
\begin{figure}[H]
	\centering
    \includegraphics[width=0.75\textwidth]{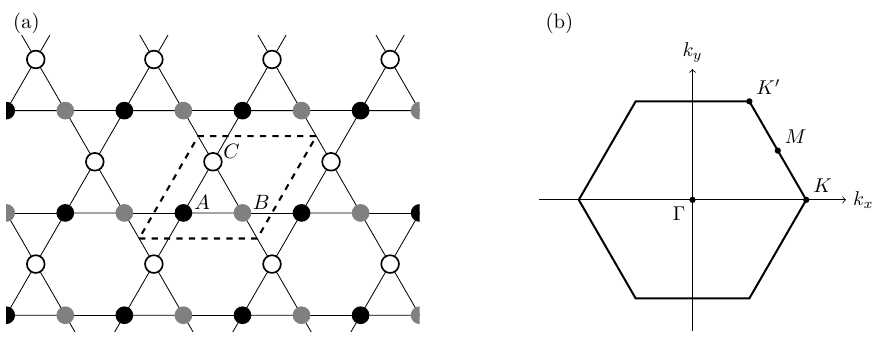}
	\caption{(a) Kagome crystal with unit cell indicated by the dashed parallelogram, and (b) the first Brillouin zone of the triangular Bravais lattice. }
\end{figure}

\begin{flushleft}
    {\bfseries B.2 Hamiltonian}
\end{flushleft}
\noindent We consider the bosonic kagome-lattice Hamiltonian of Ref.~\cite{chaudhary_2021},
\begin{equation}
    \mc{H} = \sum_i \left[\omega_0 b^\dagger_i b^\phagger_i - \frac{1}{2} \left(\lambda_0 b^\dagger_i b^\dagger_i + \text{H.c.} \right) \right] - \sum_{\langle i, j \rangle} \left[t^\phagger_{ij} b^\dagger_i b^\phagger_j + \frac{1}{2} \left(\lambda_1 b^\dagger_i b^\dagger_j + \text{H.c.} \right) \right].
\end{equation}
Here, \eq{i = (\bm{R}, \alpha)} labels a lattice site, and \eq{\langle i, j \rangle} denotes pairs of nearest-neighbor sites. For a nearest-neighbor bond connecting sublattices \eq{\alpha} and \eq{\beta}, the hopping amplitude is \eq{t_{ij} = t e^{i \varphi_{\alpha \beta}}}, with \eq{\varphi_{AB} = \varphi_{BC} = \varphi_{CA} = + \varphi/3} and \eq{\varphi_{AC} = \varphi_{CB} = \varphi_{BA} = - \varphi / 3} \cite{chaudhary_2021}. We introduce momentum space operators through the Fourier expansion
\begin{align}
    b^\dagger_{\bm{R}, \alpha} &= \frac{1}{\sqrt{N}} \sum_{\bm{k}} e^{-i\bm{k} \vdot \bm{R}} b^\dagger_{\bm{k}, \alpha},
    &
    b_{\bm{R}, \alpha} &= \frac{1}{\sqrt{N}} \sum_{\bm{k}} e^{+i\bm{k} \vdot \bm{R}} b_{\bm{k}, \alpha},
\end{align}
where \eq{N} is the number of unit cells and \eq{\bm{k} \in \mr{1BZ}}. We define \eq{n_{\alpha \beta}} as the set of Bravais lattice displacements connecting a site on sublattice \eq{\alpha} to its nearest neighbours on sublattice \eq{\beta}. For the kagome lattice,
\begin{align}
    n_{AA} &= \{ \},
    &
    n_{AB} &= \{\bm{0}, -\bm{a}_1\},
    &
    n_{AC} &= \{\bm{0}, -\bm{a}_2\},
    \\
    n_{BA} &= \{\bm{0}, \bm{a}_1\},
    &
    n_{BB} &= \{ \},
    &
    n_{BC} &= \{ \bm{0}, \bm{a}_1 - \bm{a}_2 \},
    \\
    n_{CA} &= \{\bm{0}, \bm{a}_2 \},
    &
    n_{CB} &= \{\bm{0}, \bm{a}_2 - \bm{a}_1 \},
    &
    n_{CC} &= \{ \}.
\end{align}
The nearest-neighbor form factors are \eq{\gamma_{\alpha \beta}(\bm{k}) =\sum_{\bm{\delta} \in n_{\alpha \beta}} e^{i\bm{k} \vdot \bm{\delta}}}, such that the Hamiltonian in momentum space can be written as
\begin{equation}
\begin{split}
	\mc{H} &= \sum_{\bm{k}} \sum_\alpha \left[\omega_0 b^\dagger_{\bm{k}, \alpha} b^\phagger_{\bm{k}, \alpha} - \frac{1}{2} \left(\lambda_0 b^\dagger_{\bm{k}, \alpha} b^\dagger_{-\bm{k}, \alpha} + \text{H.c.} \right) \right]
	\\
	 &- \sum_{\bm{k}} \sum_{\alpha \beta} \left[t e^{i\phi_{\alpha \beta}} \gamma_{\alpha \beta}(\bm{k}) b^\dagger_{\bm{k}, \alpha} b^\phagger_{\bm{k}, \beta} + \frac{1}{2} \left(\lambda_1 \gamma_{\alpha \beta}(\bm{k}) b^\dagger_{\bm{k}, \alpha} b^\dagger_{-\bm{k}, \beta} + \text{H.c.} \right) \right].
\end{split}
\end{equation}
Introducing the vector of operators \eq{b_{\bm{k}} = (b_{\bm{k}, A}, b_{\bm{k}, B}, b_{\bm{k}, C})} allows us to write the Hamiltonian in Nambu form as
\begin{equation}
    \mc{H} =  
    \frac{1}{2}
    \sum_{\bm{k}}
    \begin{pmatrix}
    	b^\dagger_{\bm{k}} & b^\phagger_{-\bm{k}}
    \end{pmatrix}
    \begin{pmatrix}
        K(\bm{k}) & \Delta(\bm{k})
        \\
        \Delta^*(-\bm{k}) & K^*(-\bm{k})
    \end{pmatrix}
    \begin{pmatrix}
        b^\phagger_{\bm{k}} \\ b^\dagger_{-\bm{k}}
    \end{pmatrix}
    -
    \frac{1}{2} \sum_{\bm{k}} \Tr K(\bm{k})
    =
    \frac{1}{2} \sum_{\bm{k}} \Phi^\dagger_{\bm{k}} H(\bm{k}) \Phi_{\bm{k}}  -
    \frac{1}{2} \sum_{\bm{k}} \Tr K(\bm{k}),
\end{equation}
where
\begin{align}
    K_{\alpha \beta}(\bm{k}) &= \omega_0 \delta_{\alpha \beta} - t e^{i\phi_{\alpha \beta}} \gamma_{\alpha \beta}(\bm{k}),
    &
    \Delta_{\alpha \beta}(\bm{k}) &= -\lambda_0 \delta_{\alpha \beta} - \lambda_1 \gamma_{\alpha \beta}(\bm{k}).
\end{align}

\begin{flushleft}
    {\bfseries B.3 Numerical diagonalization and computation of sector-resolved geometry}
\end{flushleft}
\noindent Following Ref.~\cite{colpa_1978}, we diagonalize the Hamiltonian at each \eq{\bm{k} \in \mr{1BZ}} by first performing a Cholesky decomposition \eq{H_{\bm{k}} = R^\dagger_{\bm{k}} R_{\bm{k}}}, followed by the spectral decomposition \eq{R_{\bm{k}} \Sigma_z R^\dagger_{\bm{k}} = U_{\bm{k}} L_{\bm{k}} U^\dagger_{\bm{k}}}. The eigenvalues in the diagonal of \eq{L_{\bm{k}}} and corresponding eigenvectors in \eq{U_{\bm{k}}} are ordered according to their norm signatures, with positive eigenvalues first and negative eigenvalues last. Defining \eq{E_{\bm{k}} = \Sigma_z L_{\bm{k}}}, which has positive diagonal entries, the Bogoliubov transformation is constructed as
\begin{equation}
	T_{\bm{k}} = R^{-1}_{\bm{k}} U_{\bm{k}} E^{1/2}_{\bm{k}},
\end{equation}
which satisfies \eq{T^\dagger_{\bm{k}} H_{\bm{k}} T_{\bm{k}} = E_{\bm{k}}} and \eq{T^\dagger_{\bm{k}} \Sigma_z T_{\bm{k}} = \Sigma_z}. For a selected set \eq{S} of positive-norm bands, we construct the projector \eq{P_{\bm{k}}= \sum_{n \in S} \tau^\phagger_n u^\phagger_n(\bm{k}) u^\dagger_n(\bm{k}) \Sigma_z} together with the complementary positive- and negative-norm projectors defined in the main text. The momentum derivatives of \eq{P_{\bm{k}}} are evaluated using central finite differences with step size \eq{\delta k = 10^{-5} a^{-1}} on a uniform \eq{N_k\times N_k} Brillouin-zone mesh with \eq{N_k = 25}. We verify convergence with respect to both parameters and compute the sector-resolved SQGTs using Eq.~\eqref{eq:SQGT} in the main text.

\begin{center}
    {\bfseries \large C: Many-body quantum metric in the quasiparticle basis}
\end{center} \label{sm:manybody}
\noindent In this appendix, we express the many-body quantum metric of Bogoliubov quasiparticle Fock states in terms of occupation-weighted contributions from the single-particle sector-resolved metrics.

\begin{flushleft}
    {\bfseries C.1 Spectral representation}
\end{flushleft}
\noindent Following the main text, we consider an isolated nondegenerate many-body eigenstate \eq{\ket{\Theta}} with projector \eq{\mc{P} = \ketbra{\Theta}} and complementary projector \eq{\mc{C} = \mc{I} - \mc{P}}. The many-body metric can be rewritten as
\begin{equation} \label{eqApp:many_body_qm}
    \mc{G}_{\mu \nu} = \Re \Tr[(\partial_\mu \mc{P}) \mc{C} (\partial_\nu \mc{P})] = \Re \Tr[\mc{P}(\partial_\mu \mc{P}) \mc{C} \, \mc{C} (\partial_\nu \mc{P}) \mc{P}] = \Re \Tr[\mc{M}^\dagger_\mu \mc{M}^\phagger_\nu], \qq{where} \mc{M}_\mu = \mc{C} (\partial_\mu \mc{P}) \mc{P},
\end{equation}
and we used \eq{\partial_\mu \mc{P} = \mc{C}(\partial_\mu \mc{P}) \mc{P} + \mc{P} (\partial_\mu \mc{P}) \mc{C}} which follows by the same argument as in Eq.~\eqref{eqA:projector_identity}. To obtain a spectral representation of \eq{\mc{M}_\mu} and hence \eq{\mc{G}_{\mu \nu}}, we differentiate the eigenvalue equation \eq{\mc{H} \mc{P} = \mc{E} \mc{P}}, giving
\begin{equation}
    (\partial_\mu \mc{H}) \mc{P} + \mc{H} (\partial_\mu \mc{P}) = (\partial_\mu \mc{E}) \mc{P} + \mc{E} (\partial_\mu \mc{P}).
\end{equation}
Applying \eq{\mc{P}'} from the left, with \eq{\Theta' \neq \Theta} and \eq{\mc{H} \mc{P}' = \mc{E}' \mc{P}'}, and \eq{\mc{P}} from the right yields
\begin{equation} \label{eqApp:useful_identity}
	\mc{P}' (\partial_\mu \mc{H}) \mc{P} = (\mc{E} - \mc{E}') \mc{P}' (\partial_\mu \mc{P}) \mc{P}.
\end{equation}
Since the selected eigenstate is isolated and nondegenerate, we can divide by \eq{\mc{E} - \mc{E}'} to obtain
\begin{equation} \label{eqApp:spectral_representation}
	\mc{P}' (\partial_\mu \mc{P}) \mc{P} = \frac{1}{(\mc{E} - \mc{E}')} \mc{P}' (\partial_\mu \mc{H}) \mc{P} \implies \mc{M}_\mu = \sum_{\Theta' \neq \Theta} \frac{1}{(\mc{E} - \mc{E}')} \mc{P}' (\partial_\mu \mc{H}) \mc{P},
\end{equation}
where we summed over all \eq{\Theta' \neq \Theta} to finally obtain \eq{\mc{M}_\mu}. We next evaluate \eq{\partial_\mu \mc{H}} in the diagonal basis.

\begin{flushleft}
    {\bfseries C.2 Hamiltonian derivative in the diagonal basis}
\end{flushleft}
\noindent Using the Bogoliubov transformation, we write
\begin{equation} \label{eqApp:hamiltonian_derivative}
    \partial_\mu \mc{H} = \frac{1}{2} \Phi^\dagger (\partial_\mu H) \Phi - \frac{1}{2}\Tr(\partial_\mu K) = \frac{1}{2} \tilde{\Phi}^\dagger T^\dagger (\partial_\mu H) T \tilde{\Phi} - \frac{1}{2} \Tr(\partial_\mu K).
\end{equation}
The Nambu redundancy \eq{H = \Sigma_x H^* \Sigma_x} allows us to choose \eq{T} to satisfy \eq{T = \Sigma_x T^* \Sigma_x} \cite{tesfaye_2025}. It then follows that
\begin{equation}
	T^\dagger (\partial_\mu H) T = \left(\Sigma_x T^* \Sigma_x \right)^\dagger \left[\partial_\mu (\Sigma_x H^* \Sigma_x)\right] (\Sigma_x T^* \Sigma_x) = \Sigma_x \left[T^\dagger (\partial_\mu H) T \right]^* \Sigma_x.
\end{equation}
Thus, \eq{T^\dagger (\partial_\mu H) T} inherits the same Nambu block structure and can be written as
\begin{equation} \label{eqApp:block_structure}
	T^\dagger (\partial_\mu H) T =
	\begin{pmatrix}
        A^\mu & B^\mu
        \\
        B^{\mu *} & A^{\mu *}
        \end{pmatrix}, \qq{where} A^\mu = A^{\mu \dagger} \qq{and} B^{\mu} = B^{\mu \ms{T}}.
\end{equation}
The symmetry properties of \eq{A^\mu} and \eq{B^\mu} follow from the Hermiticity of \eq{T^\dagger (\partial_\mu H) T}. Inserting the above block decomposition into Eq.~\eqref{eqApp:hamiltonian_derivative} gives
\begin{equation}
\begin{split}
    \partial_\mu \mc{H} &= \frac{1}{2} \tilde{\Phi}^\dagger \, T^\dagger (\partial_\mu H) T \, \tilde{\Phi} - \frac{1}{2} \Tr (\partial_\mu K)
    \\
    &=\frac{1}{2} 
    \begin{pmatrix}
        \beta^\dagger & \beta 
    \end{pmatrix}
    \begin{pmatrix}
        A^\mu & B^\mu
        \\
        B^{\mu *} & A^{\mu *}
    \end{pmatrix}
    \begin{pmatrix}
        \beta \\ \beta^\dagger 
    \end{pmatrix}
    - \frac{1}{2} \Tr(\partial_\mu K)
    \\
    &=
    \frac{1}{2} \left(\beta^\dagger A^\mu \beta + \beta A^{\mu *} \beta^\dagger\right) + \frac{1}{2}\left(\beta^\dagger B^\mu \beta^\dagger + \beta B^{\mu *} \beta \right) - \frac{1}{2} \Tr(\partial_\mu K)
    \\
    &= \sum_{n, m = 1}^N \left[ \frac{1}{2}  \left(A^\mu_{nm} + A^{\mu *}_{mn} \right) \beta^\dagger_n \beta^\phagger_m + \frac{1}{2} \left( B^\mu_{nm} \beta^\dagger_n \beta^\dagger_m + B^{\mu *}_{nm} \beta^\phagger_n \beta^\phagger_m \right) \right] + \frac{1}{2} \Tr(A^{\mu *} - \partial_\mu K),
\end{split}
\end{equation}
where we used the commutation relation \eq{[\beta^\phagger_n, \beta^\dagger_m] = \delta_{nm}} for the bosonic quasiparticle operators. Eq.~\eqref{eq:hamiltonian_derivative} of the main text is obtained from the above equation by using that \eq{A^\mu} is Hermitian and \eq{B^\mu} is symmetric. For later use, it is also useful to decompose the Hamiltonian derivative into sectors according to their change in quasiparticle number as
\begin{equation} \label{eqApp:dH_decomposed}
    \partial_\mu \mc{H} = \partial_\mu \mc{H}^{(0)} + \partial_\mu \mc{H}^{(+2)} + \partial_\mu \mc{H}^{(-2)} + \text{constant}, 
\end{equation}
where
\begin{align}
    \partial_\mu \mc{H}^{(0)} &= \sum_{n, m = 1}^N A^\mu_{nm} \beta^\dagger_n \beta^\phagger_m, 
    &
    \partial_\mu \mc{H}^{(+2)} &= \sum_{n, m = 1}^N \frac{1}{2} B^\mu_{nm} \beta^\dagger_n \beta^\dagger_m,
    &
    \partial_\mu \mc{H}^{(-2)} &=  \sum_{n, m = 1}^N \frac{1}{2} B^{\mu *}_{nm} \beta^\phagger_n \beta^\phagger_m.
\end{align}
We next determine how each sector acts on the many-body eigenstates to express \eq{\mc{M}_\mu} in the diagonal basis.

\begin{flushleft}
    {\bfseries C.3 Transition sectors}
\end{flushleft}
\noindent Inserting Eq.~\eqref{eqApp:dH_decomposed} into Eq.~\eqref{eqApp:spectral_representation}, we obtain
\begin{equation} \label{eqApp:M_decomposed}
    \mc{M}_\mu = \mc{M}^{(0)}_\mu + \mc{M}^{(+2)}_\mu + \mc{M}^{(-2)}_\mu, \qq{where} \mc{M}^{(s)}_\mu = \sum_{\Theta' \neq \Theta} \frac{1}{(\mc{E} - \mc{E}')} \mc{P}' \left( \partial_\mu \mc{H}^{(s)} \right) \mc{P}.
\end{equation}
To evaluate these, we write the many-body projector as \eq{\mc{P} = \ketbra{\Theta}}, 
where \eq{\ket{\Theta} = \ket{n_1, n_2, \dots, n_N}} is a bosonic quasiparticle Fock state with occupation numbers \eq{n_1, n_2, \dots, n_N}. The quasiparticle operators act as
\begin{align}
	\beta^\phagger_m \ket{\Theta} &= \sqrt{n_m} \ket{\Theta - e_m},
	&
	\beta^\dagger_m \ket{\Theta} &= \sqrt{n_m + 1} \ket{\Theta + e_m},
\end{align}
where \eq{e_m} denotes a unit change in the occupation of the \eq{m}-th mode. The relevant products of quasiparticle operators act as
\begin{align}
	\beta^\dagger_n \beta^\phagger_m \ket{\Theta} &= \sqrt{w^{(0)}_{nm}} \ket{\Theta + e_n - e_m}, & w^{(0)}_{nm} &= (n_n + 1 - \delta_{nm}) n_m,
	\\
	\beta^\dagger_n \beta^\dagger_m \ket{\Theta} &= \sqrt{w^{(+2)}_{nm}} \ket{\Theta + e_n + e_m}, & w^{(+2)}_{nm} &= (n_n + 1) (n_m + 1 + \delta_{nm}),
	\\
	\beta^\phagger_n \beta^\phagger_m \ket{\Theta} &= \sqrt{w^{(-2)}_{nm}} \ket{\Theta - e_n - e_m}, & w^{(-2)}_{nm} &= n_n (n_m - \delta_{nm}).
\end{align}
Using these in Eq.~\eqref{eqApp:M_decomposed} gives
\begin{align}
	\mc{M}^{(0)}_\mu &= \sum_{\Theta' \neq \Theta} \frac{1}{(\mc{E} - \mc{E}')} \ketbra{\Theta'} \sum_{n, m = 1}^N A^\mu_{nm} \beta^\dagger_n \beta^\phagger_m \ketbra{\Theta} = -\sum_{\substack{n, m = 1 \\ n \neq m}}^N \frac{A^\mu_{nm}}{(+\varepsilon_n - \varepsilon_m)} \sqrt{w^{(0)}_{nm}} \ket{\Theta + e_n - e_m}\bra{\Theta},
	\\
	\mc{M}^{(+2)}_\mu &= \sum_{\Theta' \neq \Theta} \frac{1}{(\mc{E} - \mc{E}')} \ketbra{\Theta'} \sum_{n, m = 1}^N \frac{1}{2} B^\mu_{nm} \beta^\dagger_n \beta^\dagger_m \ketbra{\Theta} = -\frac{1}{2} \sum_{n, m = 1}^N \frac{B^\mu_{nm}}{(+\varepsilon_n + \varepsilon_m)} \sqrt{w^{(+2)}_{nm}} \ket{\Theta + e_n + e_m} \bra{\Theta},
	\\
	\mc{M}^{(-2)}_\mu &= \sum_{\Theta' \neq \Theta} \frac{1}{(\mc{E} - \mc{E}')} \ketbra{\Theta'} \sum_{n, m = 1}^N \frac{1}{2} B^{\mu *}_{nm} \beta^\phagger_n \beta^\phagger_m \ketbra{\Theta} = -\frac{1}{2} \sum_{n, m = 1}^N \frac{B^{\mu *}_{nm}}{(-\varepsilon_n - \varepsilon_m)} \sqrt{w^{(-2)}_{nm}} \ket{\Theta - e_n - e_m} \bra{\Theta}.
\end{align}
Here we used the orthogonality of the many-body eigenstates, with the corresponding energy differences determined by the quasiparticle energies \eq{\varepsilon_n}. Inserting the above equations into Eq.~\eqref{eqApp:many_body_qm}, we obtain
\begin{equation}
    \mc{G}_{\mu \nu} = \mc{G}^{(0)}_{\mu \nu} + \mc{G}^{(+2)}_{\mu \nu} + \mc{G}^{(-2)}_{\mu \nu}, \qq{where} \mc{G}^{(s)}_{\mu \nu} = \Re \Tr[\mc{M}^{(s)\dagger}_\mu \mc{M}^{(s)}_\nu].
\end{equation}
The number-conserving sector contribution is
\begin{equation} \label{eqApp:G_0}
	\mc{G}^{(0)}_{\mu \nu} = \sum_{\substack{n, m = 1 \\ n \neq m}}^N \sum_{\substack{r, s = 1 \\ r \neq s}}^N \frac{\Re\left(A^{\mu *}_{nm} A^\nu_{rs}\right)}{(\varepsilon_n - \varepsilon_m)(\varepsilon_r - \varepsilon_s)} \sqrt{w^{(0)}_{nm} w^{(0)}_{r s}}  \ip{\Theta + e_n - e_m}{\Theta + e_r - e_s} 
	=
	 \sum_{\substack{n, m = 1 \\ n \neq m}}^N \frac{\Re(A^{\mu *}_{nm} A^\nu_{nm})}{(\varepsilon_n - \varepsilon_m)^2} w^{(0)}_{nm},
\end{equation}
where orthogonality requires \eq{e_n - e_m = e_r - e_s}. Since \eq{n \neq m} and \eq{r \neq s}, this is only possible for \eq{r = n} and \eq{s = m}. The pair-creation and annihilation sectors are
\begin{align} \label{eqApp:G_2}
	\mc{G}^{(+2)}_{\mu \nu} &= \frac{1}{4} \sum_{n, m = 1}^N \sum_{r, s = 1}^N \frac{\Re(B^{\mu *}_{nm} B^{\nu}_{rs})}{(\varepsilon_n + \varepsilon_m) (\varepsilon_r + \varepsilon_s)} \sqrt{w^{(+2)}_{nm} w^{(+2)}_{rs}} \ip{\Theta + e_n + e_m}{\Theta + e_r + e_s} 
	\\
	&= \frac{1}{4} \sum_{n, m = 1}^N \frac{\Re(B^{\mu *}_{nm} B^{\nu}_{nm})}{(\varepsilon_n + \varepsilon_m)^2} w^{(+2)}_{nm}(2 - \delta_{nm}),
	\\[0.5cm]
	\mc{G}^{(-2)}_{\mu \nu} &= \frac{1}{4} \sum_{n, m = 1}^N \sum_{r, s = 1}^N \frac{\Re(B^{\mu}_{nm} B^{\nu *}_{rs})}{(-\varepsilon_n - \varepsilon_m)(-\varepsilon_r - \varepsilon_s)} \sqrt{w^{(-2)}_{nm} w^{(-2)}_{rs}} \ip{\Theta - e_n - e_m}{\Theta - e_r - e_s}
	\\
	&= \frac{1}{4} \sum_{n, m = 1}^N \frac{\Re(B^{\mu}_{nm} B^{\nu *}_{nm})}{(-\varepsilon_n - \varepsilon_m)^2} w^{(-2)}_{nm} (2 - \delta_{nm}).
\end{align}
The pair-creation overlap is \eq{\ip{\Theta + e_n + e_m}{\Theta + e_r + e_s} = \delta_{nr} \delta_{ms} + \delta_{ns} \delta_{mr} - \delta_{nm} \delta_{rs} \delta_{nr}}, with an analogous expression for the pair-annihilation sector. Together with \eq{B^\mu} being symmetric, this yields the factor of \eq{2 - \delta_{nm}}. We next relate the combinations of \eq{A^\mu}, \eq{B^\mu}, and the quasiparticle energies appearing above to the single-particle sector-resolved metrics.

\vspace{1.5cm}

\begin{flushleft}
    {\bfseries C.4 Relation to sector-resolved SQGT}
\end{flushleft}
\noindent Using the column convention for \eq{T} in the main text, we obtain the matrix elements for \eq{n,m=1,\dots,N} in Eq.~\eqref{eqApp:block_structure},
\begin{align}
	A^\mu_{nm} &= \left[T^\dagger (\partial_\mu H) T \right]_{n,m} = u^\dagger_n (\partial_\mu H) u^\phagger_m,
	&
	B^\mu_{nm} &= \left[T^\dagger (\partial_\mu H) T \right]_{n,m + N} = u^\dagger_n (\partial_\mu H) u^\phagger_{m + N}.
\end{align}
Since \eq{A^\mu} is Hermitian, we have
\begin{align}
	A^{\mu *}_{nm} A^{\nu}_{nm} &= A^\mu_{mn} A^\nu_{nm} = u^\dagger_m (\partial_\mu H) u^\phagger_n \,\, u^\dagger_n (\partial_\nu H) u^\phagger_m  = \Tr[u^\phagger_n u^\dagger_n (\partial_\nu H) u^\phagger_m u^\dagger_m (\partial_\mu H)].
\end{align}
Similarly, Hermiticity of \eq{\partial_\mu H} gives
\begin{equation}
	B^{\mu *}_{nm} B^\nu_{nm} = \left[u^\dagger_n (\partial_\mu H) u^\phagger_{m + N} \right]^* u^\dagger_n (\partial_\nu H) u^\phagger_{m + N} = u^\dagger_{m + N} (\partial_\mu H) u^\phagger_n \,\, u^\dagger_n (\partial_\nu H) u^\phagger_{m + N} = \Tr[u_n u^\dagger_n (\partial_\nu H) u^\phagger_{m +N} u^\dagger_{m + N} (\partial_\mu H)].
\end{equation}
We now insert factors of \eq{1_{2N} = \Sigma_z \Sigma_z} to obtain
\begin{align} 
	A^{\mu *}_{nm} A^\nu_{nm} &= \Tr[u^\phagger_n u^\dagger_n \Sigma_z (\Sigma_z \partial_\nu H) u^\phagger_m u^\dagger_m \Sigma_z (\Sigma_z \partial_\mu H)] = \tau_n \tau_m \Tr[P_n (\partial_\nu D) P_m (\partial_\mu D)], \label{eqApp:A}
	\\
	B^{\mu *}_{nm} B^{\nu}_{nm} &= \Tr[u^\phagger_n u^\dagger_n \Sigma_z (\Sigma_z \partial_\nu H) u^\phagger_{m + N} u^\dagger_{m + N} \Sigma_z (\Sigma_z \partial_\mu H)] = \tau_n \tau_{m + N} \Tr[P_n (\partial_\nu D) P_{m + N} (\partial_\mu D)]. \label{eqApp:B}
\end{align}
Here we recognized the projector \eq{P_n = \tau^\phagger_n u^\phagger_n u^\dagger_n \Sigma_z} together with the dynamical matrix \eq{D = \Sigma_z H}. We next use a simple identity to rewrite the above expressions in terms of derivatives of the projectors to identify them with the symplectic metric. The dynamical matrix satisfies the eigenvalue equation \eq{D P_m = \lambda_m P_m} \cite{tesfaye_2025}, which follows directly from the Bogoliubov diagonalization \eq{T^\dagger H T = E}. The eigenvalues \eq{\lambda_m = (\Sigma_z E)_{mm}} are the signed quasiparticle energies, meaning that \eq{\lambda_m = \varepsilon_m} for \eq{m = 1, \dots, N} and \eq{\lambda_m = -\varepsilon_m} for \eq{m = N+1, \dots, 2N}. Differentiating the eigenvalue equation yields
\begin{equation}
	(\partial_\nu D) P_m + D (\partial_\nu P_m) = (\partial_\nu \lambda_m) P_m + \lambda_m (\partial_\nu P_m),
\end{equation}
and acting with \eq{P_n} (\eq{n \neq m}) from the left gives
\begin{equation}
	P_n (\partial_\nu D) P_m = (\lambda_m - \lambda_n) P_n (\partial_\nu P_m) = (\lambda_n - \lambda_m) (\partial_\nu P_n) P_m.
\end{equation}
Using this identity in Eqs.~(\ref{eqApp:A}, \ref{eqApp:B}), we obtain
\begin{align}
	A^{\mu *}_{nm} A^\nu_{nm} &= \tau_n \tau_m \Tr[P_n (\partial_\nu D) P_m \,\, P_m (\partial_\mu D) P_n] = (\lambda_n - \lambda_m)^2 \tau_n \tau_m \Tr[(\partial_\nu P_n) P_m (\partial_\mu P_n)],
	\\
	B^{\mu *}_{nm} B^\nu_{nm} &= \tau_n \tau_{m + N} \Tr[P_n (\partial_\nu D) P_{m + N} \,\, P_{m +N} (\partial_\mu D) P_n] = (\lambda_n - \lambda_{m + N})^2 \tau_n \tau_{m + N} \Tr[(\partial_\nu P_n) P_{m + N} (\partial_\mu P_n)].
\end{align}
The relevant summations in Eqs.~(\ref{eqApp:G_0}, \ref{eqApp:G_2}) run over \eq{n, m = 1, \dots, N}. Hence, using the norm-sign and eigenvalue conventions, we find
\begin{align}
	A^{\mu *}_{nm} A^\nu_{nm} &= (\varepsilon_n - \varepsilon_m)^2 \left\{ + \Tr[(\partial_\nu P_n) P_m (\partial_\mu P_n)] \right\} = (\varepsilon_n - \varepsilon_m)^2 \left(+Q^{+, nm}_{\nu \mu} \right), \label{eqApp:A_final}
	\\
	B^{\mu *}_{nm} B^\nu_{nm} &= (\varepsilon_n + \varepsilon_m)^2 \left\{-\Tr[(\partial_\nu P_n) P_{m + N} (\partial_\mu P_n)]\right\} = (\varepsilon_n + \varepsilon_m)^2 \left(-Q^{-, nm}_{\nu \mu} \right). \label{eqApp:B_final}
\end{align}
The minus sign in the second line originates from the negative norm, \eq{\tau_{m + N} = - 1}, of the intermediate mode with eigenvalue \eq{\lambda_{m + N} = -\varepsilon_m}. In the final equalities, we also identified the sector-resolved SQGT components 
\begin{equation}
    Q^{\pm, nm}_{\mu \nu} = \Tr[(\partial_\mu P_n) C^\pm_m (\partial_\nu P_n)].
\end{equation}
Summing over the intermediate mode \eq{m} gives the sector-resolved SQGT for mode \eq{n}. 

\begin{flushleft}
    {\bfseries C.5 Decomposition of the many-body metric}
\end{flushleft}
\noindent Inserting Eqs.~(\ref{eqApp:A_final}, \ref{eqApp:B_final}) into Eqs.~(\ref{eqApp:G_0}, \ref{eqApp:G_2}), gives
\begin{align}
	\mc{G}^{(0)}_{\mu \nu} &= \sum_{\substack{n, m = 1 \\ n \neq m}}^N \Re\left(+Q^{+, nm}_{\nu \mu} \right) w^{(0)}_{nm} = \sum_{\substack{n, m = 1 \\ n \neq m}}^N \left(+G^{+, nm}_{\mu \nu}\right) w^{(0)}_{nm},
	\\
	\mc{G}^{(+2)}_{\mu \nu} + \mc{G}^{(-2)}_{\mu \nu} &= \frac{1}{4} \sum_{n, m = 1}^N \left[\Re\left(-Q^{-, nm}_{\nu \mu} \right) w^{(+2)}_{nm} + \Re\left(-Q^{-, nm}_{\nu \mu} \right)^* w^{(-2)}_{nm}  \right] (2 - \delta_{nm}) = \sum_{n, m = 1}^N \left(-G^{-, nm}_{\mu \nu} \right) w^{(2)}_{nm}.
\end{align}
Here, we used the definition of the sector-resolved symplectic quantum metric \eq{G^{\pm, nm}_{\mu \nu} = \Re(Q^{\pm, nm}_{\mu \nu})} and \eq{G^{\pm, nm}_{\mu \nu} = G^{\pm, nm}_{\nu \mu}}. We also defined the pair-transition weight
\begin{equation}
	w^{(2)}_{nm} = \frac{1}{4} (2 - \delta_{nm}) \left[ w^{(+2)}_{nm} + w^{(-2)}_{nm} \right]  =\frac{1}{4} (2 - \delta_{nm}) \left(2n_n n_m + n_n + n_m + \delta_{nm} + 1 \right).
\end{equation}
Combining the number-conserving \eq{\mc{G}^{(0)}_{\mu \nu}} and pairing contributions \eq{\mc{G}^{(+2)}_{\mu \nu} + G^{(-2)}_{\mu \nu}} yields the decomposition of the many-body quantum metric used in the main text. We next apply this decomposition to two simple many-body states.

\begin{flushleft}
    {\bfseries C.6 Vacuum and single-quasiparticle many-body metrics}
\end{flushleft}
\noindent Consider first the quasiparticle vacuum defined by \eq{\beta_n \ket{0} = 0} for all \eq{n}. Inserting \eq{n_n = 0} into the occupation weights gives
\begin{equation}
    \mc{G}^{\ket{0}}_{\mu \nu} = \sum_{n, m = 1}^N \left(-G^{-, nm}_{\mu \nu} \right) \frac{1}{4} (2 - \delta_{nm}) (1 + \delta_{nm}) = \frac{1}{2} \sum_{n, m = 1}^N \left(-G^{-, nm}_{\mu \nu} \right).
\end{equation}
For the single-quasiparticle state \eq{\ket{l} = \beta^\dagger_l \ket{0}}, the occupation weights are \eq{n_n = \delta_{nl}} for all \eq{n}. The many-body metric is
\begin{equation}
\begin{split}
    \mc{G}^{\ket{l}}_{\mu \nu} &= \sum_{\substack{n, m = 1 \\ n \neq m}}^N G^{+, nm}_{\mu \nu} (\delta_{nl} + 1) \delta_{ml} + \sum_{n, m = 1}^N \left(-G^{-, nm}_{\mu \nu} \right) \frac{1}{4}(2 - \delta_{nm}) (2 \delta_{nl} \delta_{ml} + \delta_{nl} + \delta_{ml} + \delta_{nm} + 1)
    \\
    &= \sum_{\substack{n, m = 1 \\ n \neq m}}^N G^{+, nm}_{\mu \nu} \delta_{ml} + \sum_{n, m = 1}^N \left(-G^{-, nm}_{\mu \nu} \right) \frac{1}{2} (1 + \delta_{nl} + \delta_{ml})
    \\
    &= \sum_{\substack{n = 1 \\ n \neq l}}^N G^{+, nl}_{\mu \nu} + \frac{1}{2} \sum_{n, m = 1}^N \left(-G^{-, nm}_{\mu \nu} \right) + \frac{1}{2} \sum_{n = 1}^N \left(-G^{-, ln}_{\mu \nu} - G^{-, nl}_{\mu \nu} \right).
\end{split}
\end{equation}
Subtracting the vacuum metric and using the mode-exchange symmetry \eq{G^{\pm, nm}_{\mu \nu} = G^{\pm, mn}_{\mu \nu}}, which follows from Eqs.~(\ref{eqApp:A_final}, \ref{eqApp:B_final}) by the Hermiticity of \eq{A^\mu} and the symmetry of \eq{B^\mu}, we obtain
\begin{equation}
    \mc{G}^{\ket{l}}_{\mu \nu} - \mc{G}^{\ket{0}}_{\mu \nu} = \sum_{\substack{n = 1 \\ n \neq l}}^N G^{+, ln}_{\mu \nu} + \sum_{n = 1}^N \left(-G^{-, ln}_{\mu \nu} \right) = G^{+, l}_{\mu \nu} - G^{-, l}_{\mu \nu} = G^{\mr{pos}, l}_{\mu \nu}.
\end{equation}
Summing over the intermediate modes gives the sector-resolved metrics \eq{G^{\pm,l}_{\mu\nu}} of mode \eq{l}, whose difference yields the positive-semidefinite metric introduced in the main text.

\begin{center}
    {\bfseries \large D: Many-body quantum metric and transition rates}
\end{center} \label{sm:rates}
\noindent In this appendix, we derive the relation between frequency-integrated transition rates and the many-body quantum metric following Ref.~\cite{ozawa_2018}. We consider a weak time-dependent modulation of the parameters about a reference point \eq{\lambda_\star}, such that \eq{\lambda(t) = \lambda_\star + \delta \lambda(t)}. Expanding the Hamiltonian to linear order in the modulation gives
\begin{equation}
    \mc{H}(t) = \frac{1}{2} \Phi^\dagger \left[H(\lambda_\star) + \sum_\mu \delta \lambda_\mu(t) \partial_\mu H \big|_{\lambda_\star} + \mc{O}(\delta \lambda^2) \right] \Phi = \mc{H}_0 + \mc{V}(t) + \mc{O}(\delta \lambda^2).
\end{equation}
We consider harmonic parameter variations of the form \eq{\delta \lambda_\mu(t) = f_\mu(\omega) e^{-i\omega t} + f^*_\mu(\omega) e^{i\omega t}} with \eq{\omega > 0}. Within the Fermi-golden-rule approximation \cite{hemmer_2005}, the transition rate from an initial eigenstate \eq{\ket{\Theta}} to a final eigenstate \eq{\ket{\Theta'}} is given by
\begin{equation}
    \Gamma_{\Theta \to \Theta'}(\omega) = \frac{2\pi}{\hbar} \abs{\mel{\Theta'}{\nabla \mc{H} \vdot f(\omega)}{\Theta}}^2 \delta(\mc{E}' - \mc{E} - \hbar \omega) +  \frac{2\pi}{\hbar} \abs{\mel{\Theta'}{\nabla \mc{H} \vdot f^*(\omega)}{\Theta}}^2 \delta(\mc{E}' - \mc{E} + \hbar \omega),
\end{equation}
where \eq{\mc{E}' - \mc{E}} is the energy difference between the final and initial many-body states. The squared matrix element can be expressed with projectors \eq{\mc{P} = \ketbra{\Theta}{\Theta}} and \eq{\mc{P}' = \ketbra{\Theta'}{\Theta'}} as
\begin{equation}
    \abs{\mel{\Theta'}{\nabla \mc{H} \vdot f(\omega)}{\Theta}}^2 = \mel{\Theta'}{\nabla \mc{H} \vdot f(\omega)}{\Theta} \mel{\Theta}{\nabla \mc{H} \vdot f^*(\omega)}{\Theta} = \sum_{\mu \nu} f_\mu(\omega) \Tr[\mc{P}' (\partial_\mu \mc{H}) \mc{P} (\partial_\nu \mc{H})] f^*_\nu(\omega).
\end{equation}
We rewrite the above equation in terms of projector derivatives using Eq.~\eqref{eqApp:useful_identity},
\begin{equation}
    \Tr[\mc{P}' (\partial_\mu \mc{H}) \mc{P} (\partial_\nu \mc{H})] = \Tr[\mc{P} (\partial_\nu \mc{H}) \mc{P}' \mc{P}' (\partial_\mu \mc{H}) \mc{P}] = (\mc{E}' - \mc{E})^2 \Tr[(\partial_\nu \mc{P}) \mc{P}' (\partial_\mu \mc{P})].
\end{equation}
Choosing the modulation amplitudes as \eq{f_\mu(\omega) = A v_\mu / \omega}, with frequency-independent amplitude \eq{A \in \mathbb{C}} and direction \eq{v_\mu \in \mathbb{R}}, gives
\begin{equation}
    \Gamma_{\Theta \to \Theta'}(\omega) = 2\pi \hbar \abs{A}^2 \sum_{\mu \nu} v_\nu \Tr[(\partial_\nu \mc{P}) \mc{P}' (\partial_\mu \mc{P})] v_\mu \left(\frac{\mc{E}' - \mc{E}}{\hbar\omega}\right)^2 \left[\delta(\mc{E}' - \mc{E} - \hbar \omega) + \delta(\mc{E}' - \mc{E} + \hbar \omega) \right].
\end{equation}
Integrating over frequencies and summing over all final states yields
\begin{equation}
\begin{split}
    \Gamma_\Theta = \sum_{\Theta' \neq \Theta} \int\limits^\infty_0 \!\! \dd \omega \, \Gamma_{\Theta \to \Theta'}(\omega) &= 2\pi \abs{A}^2 \sum_{\mu \nu} \sum_{\Theta' \neq \Theta}  v_\nu \Tr[(\partial_\nu \mc{P}) \mc{P}' (\partial_\mu \mc{P})] v_\mu \left[\theta(\mc{E}' - \mc{E}) + \theta(\mc{E} - \mc{E}') \right]
    \\
    &= 2\pi \abs{A}^2 \sum_{\mu \nu} v_\nu \Tr[(\partial_\nu \mc{P}) (\mc{I} - \mc{P}) (\partial_\mu \mc{P})] v_\mu = 2\pi \abs{A}^2 \sum_{\mu \nu} v_\nu \mc{Q}_{\nu \mu} v_\mu
\end{split}
\end{equation}
where \eq{\theta(x)} denotes the Heaviside step function and we have used the completeness of the many-body eigenstates. Finally, identifying the many-body QGT and using that only its symmetric part contributes because \eq{v_\mu v_\nu} is symmetric in the parameter indices, we obtain \eq{\Gamma_\Theta = 2\pi \abs{A}^2 v^\ms{T} \mc{G} v}.

\end{document}